\documentclass[conference]{IEEEtran}
\IEEEoverridecommandlockouts
\usepackage{cite}
\usepackage{amsmath,amssymb,amsfonts}
\usepackage{algorithmicx}
\usepackage{graphicx}
\usepackage{textcomp}

\usepackage{algorithm}
\usepackage{algpseudocode}
\usepackage{booktabs}
\usepackage{makecell}

\usepackage{xcolor}
\begin{document}

\title{LLM-PTP: A Transparent and Adaptive GPU+PIM Co-Design for LLM Inference}

\author{Gang Liu, ~\IEEEmembership{Member,~IEEE,}
    Guizhe Zhang,
    Junyan Hu\textsuperscript{*},
    Jianguo Chen, ~\IEEEmembership{Member,~IEEE,}
    Lixin Duan, ~\IEEEmembership{Member,~IEEE,}
    % \thanks{This work was supported in part by the Science, Technology and Innovation Project of Shenzhen Longhua District (No. 20260309G23410662).}
    \thanks{Manuscript created June, 2026. (* Corresponding author: Junyan Hu).}
    \thanks{Gang Liu, Guizhe Zhang, and Lixin Duan are with the Shenzhen Institute for Advanced Study, University of Electronic Science and Technology of China. (e-mail: gliu29@uestc.edu.cn, 2023090901006@std.uestc.edu.cn, and lxduan@uestc.edu.cn)}
    \thanks{Junyan Hu is with Xi'an University of Posts and Telecommunications, Xi'an, Shaanxi, 710061, China.(e-mail: junyanhu@xupt.edu.cn)}
    \thanks{Jianguo Chen is with the Sun Yat-sen University School of Software Engineering, Sun Yat-sen University, Zhuhai, Guangdong 519082, China. (e-mail: chenjg33@mail.sysu.edu.cn)}}

\maketitle

\begin{abstract}
 Large language model (LLM) inference exhibits strong phase asymmetry: prefill is largely compute-bound, whereas decoding is increasingly bottlenecked by memory-intensive KV-cache accesses. GPU+PIM heterogeneous architectures are a promising solution, but existing designs still suffer from costly GPU-side layout adaptation, static offloading decisions that fail to track runtime dynamics, and weak support for online data-layout maintenance. To address these limitations, we propose LLM-PTP, a GPU+PIM co-design for LLM inference with transparent address management. LLM-PTP introduces a SRAM+ATU-based translation layer that decouples GPU requests from PIM physical organization and eliminates explicit GPU-side data reorganization. It further combines a layer-wise runtime-corrected scheduler with an Active/Shadow dual-table mechanism to support adaptive operator placement and low-disruption online remapping. Evaluations on gem5 show that LLM-PTP improves end-to-end decoding performance over PAISE by up to $4.3\%$ on GPT-2 and $4.0\%$ on Llama2-7B, while substantially reducing PIM ingress adaptation overhead and incurring negligible average overhead for online remapping. These results demonstrate that LLM-PTP provides a practical and efficient GPU+PIM architecture for long-context LLM inference.
\end{abstract}


\section{Introduction}

% Large Language Model (LLM) inference exhibits a strong phase asymmetry \cite{ma2026cd, agrawal2024taming, vaswani2017attention}. As shown in Figure \ref{figure_1.svg}. While the prefill stage is dominated by compute-intensive GEMM operations and maps efficiently to modern GPUs \cite{qin2025nvcim, ma2025apt}, the decoding stage is increasingly constrained by KV-cache accesses and memory bandwidth \cite{hou2025nora}. As context lengths continue to grow, decoding becomes the dominant contributor to end-to-end inference latency and suffers from low compute utilization due to the memory wall.
% Decoding dominates the inference pipeline, typically contributing more than $98\%$ of total inference latency \cite{ning2023skeleton}, and is therefore fundamentally bottlenecked by off-chip memory bandwidth. Coupled with its low arithmetic intensity, this bandwidth constraint leads to poor utilization of on-chip compute resources \cite{yang2024glitches, chen2024understanding}, ultimately degrading throughput and increasing latency \cite{lee2025paise}.

\begin{figure*}[htbp]
  \centering
  \includegraphics[width=0.95\textwidth]{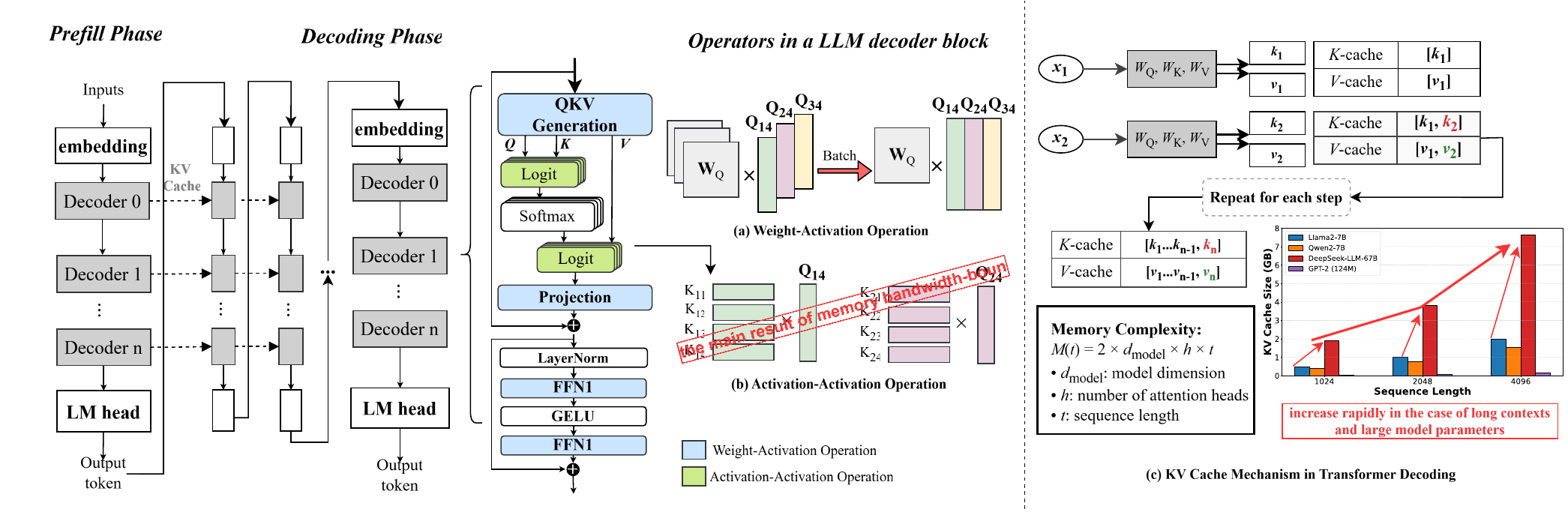}
  \caption{A Heterogeneous GPU-PIM Collaborative Architecture for LLM Inference}
  \label{figure_1.svg}
  %\vspace{-0.2in}
\end{figure*}

Large Language Model (LLM) inference exhibits a strong phase asymmetry \cite{ma2026cd, agrawal2024taming, vaswani2017attention}, as shown in Fig.~\ref{figure_1.svg}. The prefill stage is dominated by compute-intensive GEMM operations and maps efficiently to modern GPUs \cite{qin2025nvcim, ma2025apt}, whereas the decoding stage is constrained by KV-cache accesses and memory bandwidth \cite{hou2025nora}. Decoding dominates the inference pipeline, typically contributing more than $98\%$ of total inference latency \cite{ning2023skeleton}, and its low arithmetic intensity leads to poor utilization of on-chip compute resources \cite{yang2024glitches, chen2024understanding}, ultimately degrading throughput and increasing latency \cite{lee2025paise}.

% \begin{figure*}[htbp]
%   \centering
%   \includegraphics[width=0.95\textwidth]{figures/figure_1.pdf}
%   \caption{Collaborative Architecture for LLM Inference}
%   \label{figure_1}
% \end{figure*}

Processing-in-Memory (PIM) has emerged as a promising solution to this challenge by executing memory-intensive operators near memory arrays and reducing costly data movement \cite{park2024attacc, heo2024neupims,he2020newton,  chen2025attenpim}. Recent GPU+PIM heterogeneous systems exploit the complementary strengths of the two architectures by assigning compute-intensive operators to GPUs and bandwidth-bound operators to PIM, thereby improving throughput and energy efficiency for long-context LLM inference. A representative example is PAISE~\cite{lee2025paise}, which combines operator offloading, data-layout adjustment (DLA), and interleaved GEMV execution to accelerate Transformer decoding on HBM-PIM systems.
Despite their potential, existing GPU+PIM systems still suffer from three important limitations.

%Leveraging Processing-In-Memory (PIM) to host decoding-phase operations has demonstrated remarkable efficacy in accelerating GEMV computations \cite{park2024attacc, heo2024neupims,he2020newton,  chen2025attenpim}. By tight-coupling processing units with memory, these architectures eliminate data movement bottlenecks, providing significantly higher aggregate bandwidth and architectural-level parallelism \cite{asghari2016chameleon,kal2023aespa}.
%The heterogeneous GPU-PIM architecture exhibits an inherent synergy for Large Language Model (LLM) inference workloads. In this paradigm, the powerful host GPU is dedicated to the high-concurrency, compute-intensive prefill stage, while the memory-bound autoregressive decoding phase—specifically the bandwidth-constrained KV cache attention and activation-dependent operations—is offloaded to PIM units for near-data execution \cite{lee2021hardware}.
%A representative work along this line is PAISE \cite{lee2025paise}, which proposes a GPU-PIM heterogeneous inference framework for Transformer-based LLMs by combining an offloading scheduler with PIM-oriented data layout adjustment (DLA) and interleave-batched GEMV/GEMM kernels. By targeting memory-intensive attention computations during decoding, PAISE demonstrates up to $48.3\%$ execution-time reduction over GPU-only inference on real HBM-PIM hardware.

First, they require explicit GPU-side data-layout adaptation to match the physical organization of PIM. Such preprocessing introduces non-trivial software overhead and creates a tight coupling between GPU execution and PIM-specific memory layouts.
%, reducing architectural transparency.

Second, offloading decisions are primarily based on static analytical models. In practice, execution latency is affected by runtime factors such as resource contention, memory-system interference, and workload dynamics. Consequently, static scheduling policies often fail to capture actual execution behavior, leading to suboptimal operator placement and heterogeneous load imbalance.

Third, current designs lack effective support for online address-space evolution. During long-context decoding, continuously growing KV caches can gradually invalidate the initial placement strategy, resulting in bank-level imbalance, resource fragmentation, and reduced PIM utilization. 
%Existing approaches provide limited capability for runtime layout adaptation without interrupting active inference execution.

To address these challenges, we propose \textbf{LLM-PTP}, a transparent and adaptive GPU+PIM architecture for LLM inference. LLM-PTP introduces a SRAM-assisted Address Translation Unit (ATU) that decouples logical memory requests from the underlying PIM physical organization. To improve scheduling robustness, LLM-PTP further employs a runtime-corrected closed-loop scheduling mechanism that continuously calibrates offloading decisions using execution feedback. Finally, an Active/Shadow dual-table architecture enables low-disruption online remapping and runtime layout evolution.
%, allowing the system to adapt to changing access patterns during long-context decoding.

We implement LLM-PTP on Gem5 \cite{binkert2011gem5}  integrated with Samsung PIMSimulator \cite{SamsungPIMSimulator2022} and evaluate it using representative Transformer-based LLM workloads. Experimental results show that LLM-PTP improves end-to-end decoding performance by up to $4.3\%$ over PAISE on GPT-2 and $4.0\%$  on Llama2-7B. Moreover, the proposed SRAM-assisted translation mechanism substantially reduces PIM ingress adaptation overhead while introducing negligible runtime remapping cost.

The main contributions of this work are summarized as follows:
%\vspace{-0.15in}
\begin{itemize}
\item  We propose a SRAM-assisted transparent address translation layer that decouples GPU memory semantics from PIM physical organization, eliminating GPU-side data-layout adaptation overhead.
\item We design a runtime-corrected closed-loop scheduling mechanism that improves operator-placement decisions under dynamic execution conditions and enhances heterogeneous resource utilization.
\item We develop an Active/Shadow dual-table remapping mechanism that supports online layout evolution with minimal disruption to foreground inference, enabling efficient runtime address-space management for long-context LLM workloads.
\end{itemize}

\section{LLM-PTP Design Overview}
\begin{figure}[htbp]
  \centering
  \includegraphics[width=\linewidth]{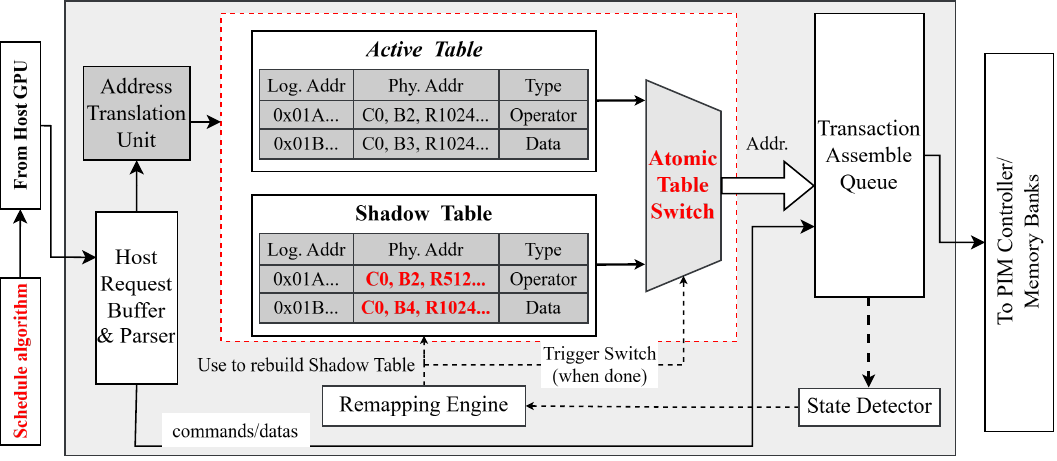}
  \caption{Internal architecture of the SRAM-based address manager}
  \label{fig:sram_arch}
\end{figure}

Fig.~\ref{fig:sram_arch} illustrates the overall architecture of \textbf{LLM-PTP}. 
%The design is motivated by three key challenges in existing GPU--PIM systems: (1) software-managed data-layout adaptation, (2) static operator-placement decisions, and (3) the lack of runtime support for layout evolution under growing KV caches.
%To address these challenges, LLM-PTP introduces three tightly integrated components.

% First, a \textbf{SRAM-assisted Address Translation Unit (ATU)} provides transparent logical-to-physical address translation between the GPU and PIM. Instead of exposing the physical organization of PIM to software, the ATU maintains address mappings in on-chip SRAM and dynamically resolves GPU requests into PIM physical locations, as shown in Figure \ref{fig:LLMPTP}. This design eliminates GPU-side data-layout adaptation and decouples software execution from PIM-specific memory layouts.

\begin{figure}[htbp]
	\centering
	\includegraphics[width=0.9\linewidth]{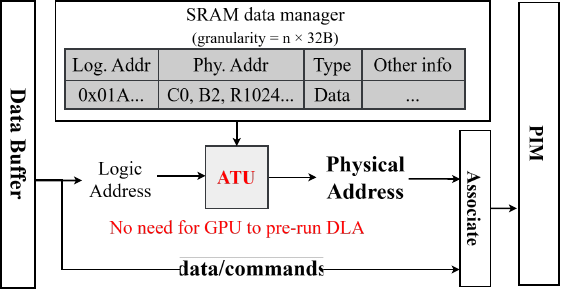}
	\caption{Execution process for SRAM-ATU address mapping}
	\label{fig:LLMPTP}
\end{figure}

First, a \textbf{SRAM-assisted Address Translation Unit (ATU)} provides transparent logical-to-physical address translation between the GPU and PIM. The ATU maintains address mappings in on-chip SRAM and dynamically resolves GPU requests into PIM physical locations, as shown in Fig.~\ref{fig:LLMPTP}.

%First, a \textbf{SRAM-assisted Address Translation Unit (ATU)} provides transparent logical-to-physical address translation between the GPU and PIM. Instead of exposing the physical organization of PIM to software, the ATU maintains address mappings in on-chip SRAM and dynamically resolves GPU requests into PIM physical locations, as shown in Fig.~\ref{fig:LLMPTP}.

% Second, LLM-PTP employs a \textbf{runtime-corrected scheduling engine} for heterogeneous operator placement. Unlike prior approaches that rely solely on static analytical models, the scheduler continuously incorporates runtime execution feedback to refine offloading decisions between the GPU and PIM. This closed-loop mechanism improves scheduling robustness under dynamic workloads and varying resource conditions.

Second, LLM-PTP employs a \textbf{runtime-corrected scheduling engine} for heterogeneous operator placement. Unlike prior approaches that rely solely on static analytical models, the scheduler continuously incorporates runtime execution feedback to refine offloading decisions between the GPU and PIM.

% Third, LLM-PTP incorporates a \textbf{State Detector} and a \textbf{Remapping Engine} to support online layout evolution. During long-context decoding, these components monitor bank-level utilization and memory-access contention, and perform background data migration together with mapping-table updates when imbalance is detected. To avoid interrupting foreground execution, LLM-PTP adopts an Active/Shadow dual-table mechanism that enables atomic mapping updates with minimal runtime overhead.
Third, LLM-PTP incorporates a \textbf{State Detector} and a \textbf{Remapping Engine} to support online layout evolution. During long-context decoding, these components monitor bank-level utilization and memory-access contention, and perform background data migration together with mapping-table updates when imbalance is detected. To avoid interrupting foreground execution, LLM-PTP adopts an Active/Shadow dual-table mechanism that enables atomic mapping updates.

\section{Detailed Design of LLM-PTP}
\label{DetailedDesignofLLMPTP}

% This section details the design of LLM-PTP from three aspects. First, we present an SRAM-based address translation mechanism that records data types, logical addresses, and physical mappings in SRAM, thereby decoupling address management from the GPU through a lightweight indirection layer. Second, we describe the runtime scheduling algorithm of LLM-PTP, which jointly leverages model-level characteristics, GPU/PIM hardware configurations, and per-layer latency feedback to support adaptive scheduling decisions. Finally, we explain the organization, maintenance, and update protocol of the Active/Shadow Tables in SRAM.

%This section provides a detailed description of each component of LLM-PTP. First, we propose an SRAM-based address mapping method, which stores the data type, logical address, and corresponding physical address in SRAM, aiming to reduce the processing burden of the GPU through this middleware approach. Then, we explain the scheduling algorithm of LLM-PTP, which is based on model configuration and hardware configuration of GPU and PIM, integrates the time feedback loop of different layers of LLM, and achieves targeted dynamic adjustment. Finally, we describe how the Active Table and Shadow Table in SRAM are maintained and updated.
\begin{table*}[htbp]
\centering
\caption{Definitions of core parameters in the hierarchical time-corrected closed-loop dynamic scheduler.}
\label{tab:parameter_definitions}
\small
\setlength{\tabcolsep}{10pt}
\renewcommand{\arraystretch}{1.05}
\begin{tabular}{|l|l|l|l|}
\toprule
\textbf{Symbol} & \textbf{Definition} & \textbf{Symbol} & \textbf{Definition} \\
\midrule
\hline
$\phi$ & Inference phase ($\textit{Prefill}$ or $\textit{Decoding}$) 
& $\eta_l$ & Layer-wise time correction coefficient \\
\hline
$l_{\mathrm{type}}$ & Operator type ($\textit{FC}$, $\textit{AS}$, or $\textit{AV}$)
& $\lambda$ & EMA smoothing factor, $\lambda \in [0.7, 0.9]$ \\
\hline
$l$ & Decoder layer index
& $s_{\mathrm{th}}$ & Sequence-length threshold for offloading \\
\hline
$s$ & Current sequence length
& $\alpha_{\mathrm{k}}$ & effectiveness of PIM \\
\hline
$L_{\mathrm{seq}}$ & Maximum sequence length
& $T_{avg,act}$ & Average time within the sliding window \\
\hline
$k$ & Batch size
& $\gamma$ & Per-byte data transfer overhead \\
\hline
$T_{\mathrm{act}}[l][1\!:\!r]$ & Measured latency sequence in a sliding window
& $r$ & Sliding-window size \\
\bottomrule
\end{tabular}
\label{DefinitionsofCoreParameters}
\end{table*}

\subsection{SRAM-Assisted Transparent Address Translation}
\label{SRAM-BasedTransparentAddress}

Existing GPU--PIM systems expose PIM-specific memory layouts to software, forcing the GPU to perform explicit data-layout adaptation before offloading requests. %Such coupling introduces additional preprocessing overhead and limits portability across different PIM organizations.

LLM-PTP eliminates this dependency through a SRAM-assisted Address Translation Unit (ATU). The ATU maintains a lightweight logical-to-physical mapping table in on-chip SRAM and transparently translates GPU-visible logical addresses into PIM physical locations.
% Each mapping entry stores:
% $Entry=\langle \text{Addr}_{\text{logic}}, \text{Addr}_{\text{phys}}, \text{Type}, \text{Valid} \rangle$, where $\text{Addr}_{\text{phys}}$ is represented as
% $\langle \text{Channel}, \text{Bank}, \text{Row} \rangle$.

% Conventional GPU--PIM systems suffer from tight software--hardware coupling, since the GPU must explicitly adapt to the physical organization and execution semantics of PIM. To remove this dependency, we design an SRAM-based transparent address translation middleware that performs logical-to-physical address mapping in hardware. By introducing this indirection layer, the GPU can issue requests using a unified logical view, while the PIM-side middleware resolves them into the physical locations required by the underlying PIM substrate. In this way, the internal organization of PIM is abstracted away from the GPU, reducing software adaptation overhead and improving effective memory-space utilization.

% When a memory request arrives, the ATU performs a single SRAM lookup to obtain the corresponding physical location and generates the target PIM transaction, as shown in Fig. \ref{fig:LLMPTP}. Unlike PAISE \cite{lee2025paise}, as shown in Figure \ref{fig:example}(a), which requires GPU-side DLA preprocessing, LLM-PTP converts layout adaptation into a lightweight hardware translation operation. Consequently, the GPU only observes a unified logical address space while the physical organization of PIM remains completely hidden.
When a memory request arrives, the ATU performs a single SRAM lookup to obtain the corresponding physical location and generates the target PIM transaction, as shown in Fig.~\ref{fig:LLMPTP}. Unlike PAISE \cite{lee2025paise}, which requires GPU-side DLA preprocessing, LLM-PTP converts layout adaptation into a lightweight hardware translation operation.

% This design provides three advantages:
% \begin{itemize}
% \item Elimination of GPU-side layout adaptation.
% \item Constant-latency SRAM-based address translation.
% \item Native support for subsequent online remapping.
% \end{itemize}

\subsubsection{Translation Pipeline}

Fig.~\ref{fig:sram_arch} illustrates the internal execution flow of the proposed ATU. Each incoming GPU request first enters the Host Request Buffer, where memory requests and control commands are classified. Memory requests are forwarded to the translation pipeline, while non-address-sensitive control commands bypass the ATU through a dedicated fast path.

% The translation pipeline consists of four stages:
%
% \begin{enumerate}
% \item Logical address extraction;
% \item SRAM table lookup;
% \item Physical address reconstruction;
% \item Transaction generation.
% \end{enumerate}

The translation pipeline consists of four stages: logical address extraction, SRAM table lookup, physical address reconstruction, and transaction generation.

%Because all translation metadata reside in on-chip SRAM, address resolution can be completed within one lookup operation. The generated physical address is then converted into the \{Channel, Bank, Row\} tuple required by the PIM controller.

% Unlike conventional DLA-based approaches, the proposed pipeline removes explicit address reorganization from the critical path and converts it into a lightweight hardware lookup process.

\subsubsection{Mapping Table Organization}

% To support transparent address management, each SRAM entry stores:
%
% \[Entry=\langle Addr_{logic},Addr_{phys},Type, Valid\rangle.\]

To support transparent address management, each SRAM entry stores:
\[Entry=\langle Addr_{logic},Addr_{phys},Type, Valid\rangle.\]
$Addr_{phys}$ is represented as the $\langle Channel, Bank, Row \rangle$ tuple consumed by the PIM controller.

The \textit{Type} field identifies whether the target object corresponds to model weights, KV-cache entries, activations, or control structures, allowing differentiated management policies. The \textit{Valid} bit enables fast remapping and lazy invalidation during runtime migration.

\begin{figure}[htbp]
	\centering
	\includegraphics[width=1\linewidth]{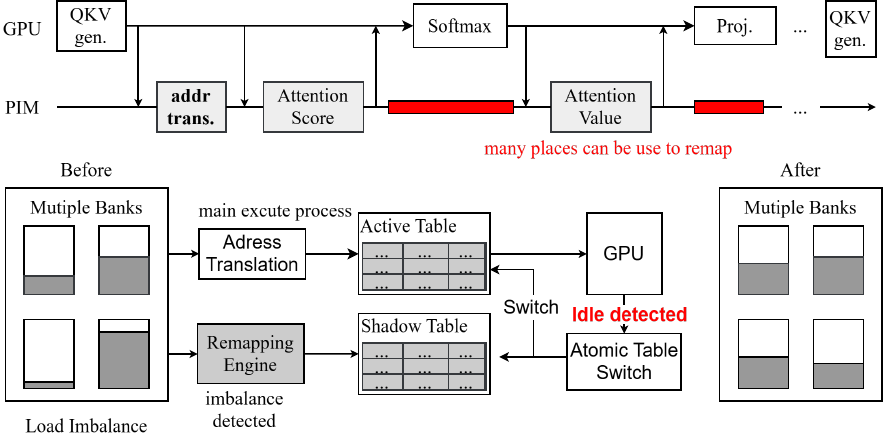}
	\caption{The top of this diagram explains the reasoning idle time of the LLM, while the bottom explains the timing, process, and triggering conditions of Active-Shadow table swapping.}
	\label{fig:Shadow_Active}
\end{figure}

Assuming a management granularity of \(G\) bytes and a PIM address space of size \(S\), the required number of entries is
\[
N_{entry}
=
\frac{S}{G}.
\]
%For a $16$GB PIM memory with $16$KB granularity, the table requires approximately one million entries, corresponding to only several MBs of SRAM storage.

% Rather than relying on the GPU to explicitly manage low-level data placement, our design offloads address translation into the PIM execution path through the middleware layer. Specifically, as indicated by the addr trans. stage in Figure \ref{fig:example}(b), the middleware maps logical addresses to PIM-executable target addresses using a lightweight SRAM-resident lookup structure, thereby replacing address reordering with fast and efficient table-based translation. This design removes the need for GPU-side involvement in physical data placement, shifts address management to the PIM side, and integrates address mapping directly into the PIM workflow.

% As a result, the proposed mechanism simplifies the GPU-side software interface while enabling a more efficient and scalable address management path for PIM execution. Section \ref{MiddlewareHardware} further details the architectural design of the middleware and analyzes how its translation mechanism is incorporated into the execution workflow.

%\subsection{Middleware Hardware Architecture.}

\label{MiddlewareHardware}

\subsection{Runtime-Corrected Scheduling}

Static offloading decisions are often inaccurate because execution latency varies with workload characteristics, resource contention, and memory-system behavior. To address this issue, LLM-PTP introduces a runtime-corrected scheduling mechanism that combines analytical modeling with execution feedback. The parameters of LLM-PTP are defined in Table \ref{DefinitionsofCoreParameters}. For each operator, the scheduler first computes a static incentive score with the PAISE model, then calibrates it with a layer-wise time-correction coefficient learned from measured execution latency, and finally decides whether to offload the operator to PIM based on the corrected score. Algorithm \ref{alg:llm_ptp_scheduling} formalizes this procedure.

\begin{algorithm}[htbp]
\caption{LLM-PTP: Layer-Wise Time-Corrected Scheduling}
\label{alg:llm_ptp_scheduling}
\begin{algorithmic}[1]
\Require 
    $\phi \in \{\text{Prefill}, \text{Decoding}\}$, $l_{\text{type}} \in \{\text{FC}, \text{AS}, \text{AV}\}$, $l \in \{1,...,L\}$
    $T_{\text{act}}[l][1..r]$, $s$, $L_{\text{seq}}$, $k$
\Ensure
    $\tau_l \in \{\text{GPU}, \text{PIM}\}$

\Statex \textbf{Data:}
\Statex $u_{\text{PAISE}} = f(\cdot)$ (PAISE static cost model), $\eta_l$, $\lambda$, $r$, $s_{\text{th}}$

\State \textbf{Init:} $\eta_l \leftarrow 1.0$ for all $l, l_{\text{type}}$

\Statex \textbf{1. Phase-Aware Gatekeeping}
\If{$\phi = \text{Prefill}$ \textbf{and} $s < s_{\text{th}}$}
    \State \Return $\tau_l \leftarrow \text{GPU}$
\EndIf

\Statex \textbf{2. PAISE Static Incentive Calculation}
\If{$l_{\text{type}} = \text{FC}$}
    \State $u_{\text{PAISE}} \leftarrow \alpha_k \cdot (L_{\text{seq}}-s) \cdot L \cdot k - \gamma \cdot d_{\text{model}}^2$
\ElsIf{$l_{\text{type}} \in \{\text{AS}, \text{AV}\}$}
    \State $u_{\text{PAISE}} \leftarrow \alpha_1 \cdot (L_{\text{seq}}-s) \cdot L \cdot h \cdot d_{\text{head}} - \gamma \cdot h \cdot d_{\text{head}} \cdot s$
\EndIf

\Statex \textbf{3. Closed-Loop Time-Correction Update}
\If{count of completed tasks in $l \geq r$}
    \State $T_{\text{avg, act}} \leftarrow \frac{1}{r}\sum_{j=1}^{r} T_{\text{act}}[l][j]$
    \State $T_{\text{static}} \leftarrow$ PAISE predicted latency
    \State $\eta_l \leftarrow \lambda \cdot \eta_l + (1-\lambda) \cdot \frac{T_{\text{avg, act}}}{T_{\text{static}}}$
\EndIf

\Statex \textbf{4. Final Offloading Decision}
\State $u_{\text{corrected}} \leftarrow u_{\text{PAISE}} - T_{\text{static}} \cdot (\eta_l - 1)$

\If{$u_{\text{corrected}} > 0$}
    \State $\tau_l \leftarrow \text{PIM}$
\Else
    \State $\tau_l \leftarrow \text{GPU}$
\EndIf

\State \Return $\tau_l$
\end{algorithmic}
\end{algorithm}

The algorithm consists of four stages. In the phase-aware gatekeeping stage, short prefill requests are directly routed to the GPU to avoid unnecessary offloading overhead. The static incentive calculation stage computes the PAISE score according to the operator type. In the closed-loop time-correction stage, the correction coefficient is updated through an exponential moving average over a sliding window of measured latencies, comparing actual execution time against the static prediction. Finally, the offloading decision stage corrects the incentive score and assigns the operator to PIM only when the corrected score remains positive, and otherwise keeps it on the GPU.

\subsection{Active/Shadow Online Remapping}

Long-context decoding continuously changes KV-cache access patterns. Consequently, an initially balanced placement may gradually evolve into a fragmented and imbalanced layout. LLM-PTP addresses this problem through an Active/Shadow dual-table architecture, as shown in Fig.~\ref{fig:Shadow_Active}.
The \textbf{Active Table} serves foreground requests and performs all online address translation. Meanwhile, the \textbf{Shadow Table} is updated in the background according to runtime profiling information collected from the PIM banks.
% The State Detector periodically monitors:
% \begin{itemize}
% \item bank utilization,
% \item access intensity,
% \item conflict rate.
% \end{itemize}

The State Detector periodically monitors bank utilization, access intensity, and conflict rate. When the imbalance exceeds a predefined threshold, the Remapping Engine constructs a new placement policy in the Shadow Table. Data migration is then performed during low-utilization periods to avoid interference with foreground inference.
After migration completes, the system performs an atomic table switch, allowing the new mapping to become effective immediately.
% Unlike conventional online reorganization schemes, LLM-PTP separates mapping construction, data migration, and table activation into independent stages. As a result, remapping overhead is largely removed from the critical execution path.
Unlike conventional online reorganization schemes, LLM-PTP separates mapping construction, data migration, and table activation into independent stages.

% Together, the SRAM-assisted ATU, runtime-corrected scheduler, and Active/Shadow remapping mechanism form a closed-loop optimization framework that continuously improves transparency, adaptability, and resource utilization throughout long-context LLM inference.

When the State Detector identifies persistent imbalance, the Remapping Engine constructs a new placement strategy inside the Shadow Table.

Instead of performing bulk migration, LLM-PTP adopts an incremental migration strategy. Data blocks are migrated during periods of low memory utilization, thereby minimizing interference with foreground inference execution.

After all affected entries have been updated, the Active and Shadow tables exchange their roles through a single-cycle atomic switch. Since foreground requests always access only one table instance, consistency is naturally preserved without requiring global synchronization.

% This design completely decouples layout construction from online address translation and enables continuous layout evolution during long-context decoding.

\section{Evaluation}

\subsection{Methodology and Setup}

We implement LLM-PTP on Gem5 \cite{binkert2011gem5} integrated with Samsung PIMSimulator \cite{SamsungPIMSimulator2022} and evaluate it using representative Transformer-based LLM workloads. Following prior GPU--PIM studies \cite{touvron2023llama, comcom_gpt2_small_hf, llama2_7b_hf, qwen2_7b_hf, deepseek-llm}, experiments are conducted in System Emulation (SE) mode.

\begin{figure}[htbp]
	\centering
	\includegraphics[width=1\linewidth]{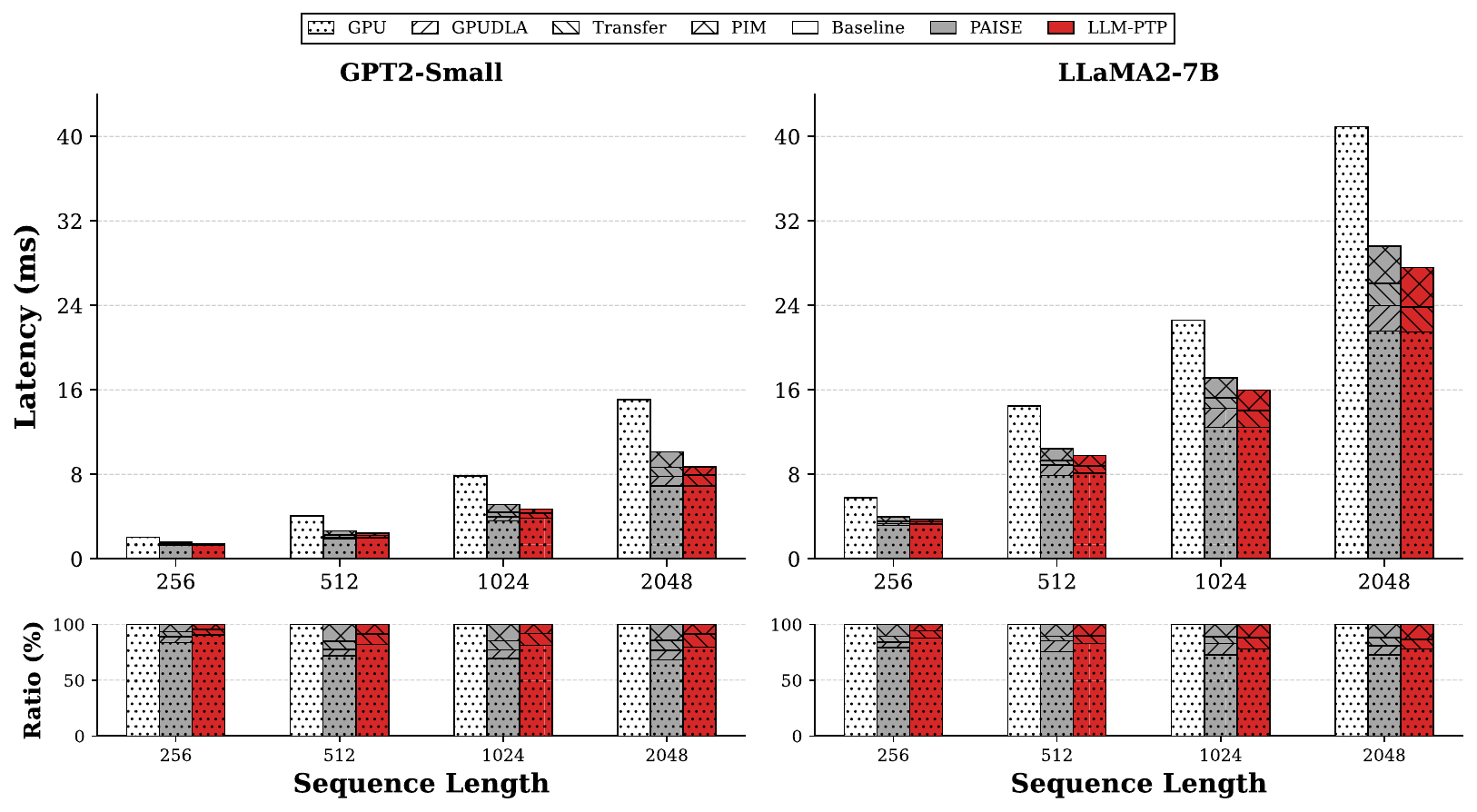}
	\caption{Runtime analysis of baseline, PAISE, and LLM-PTP strategies on GPT2-small and LLama2-7B, the baseline here refers to GPU-only}
	\label{fig:breakdown}
\end{figure}

\begin{figure}[htbp]
	\centering
	\includegraphics[width=\linewidth]{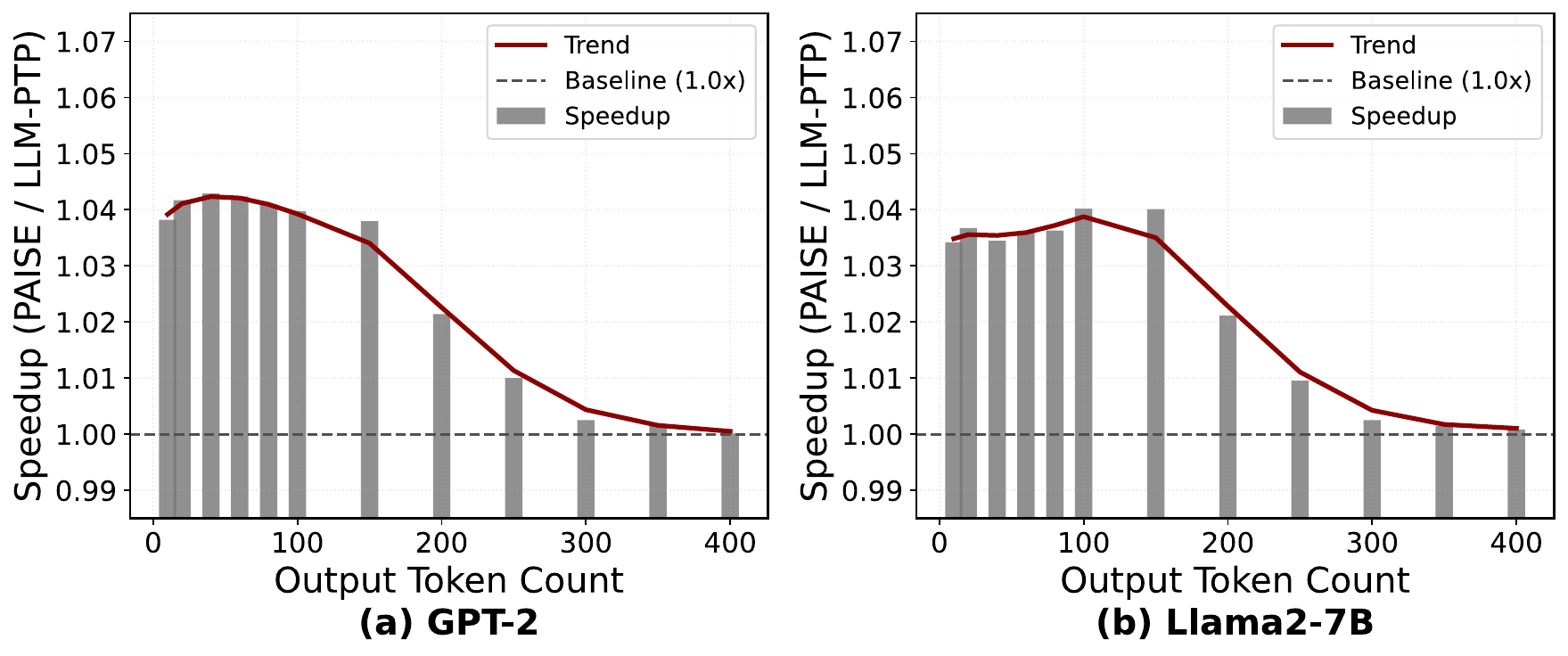}
	\caption{Performance speedup of LLM-PTP over static PAISE layout}
	\label{fig:speedup}
\end{figure}

\begin{figure}[htbp]
  \centering
  \includegraphics[width=0.75\linewidth]{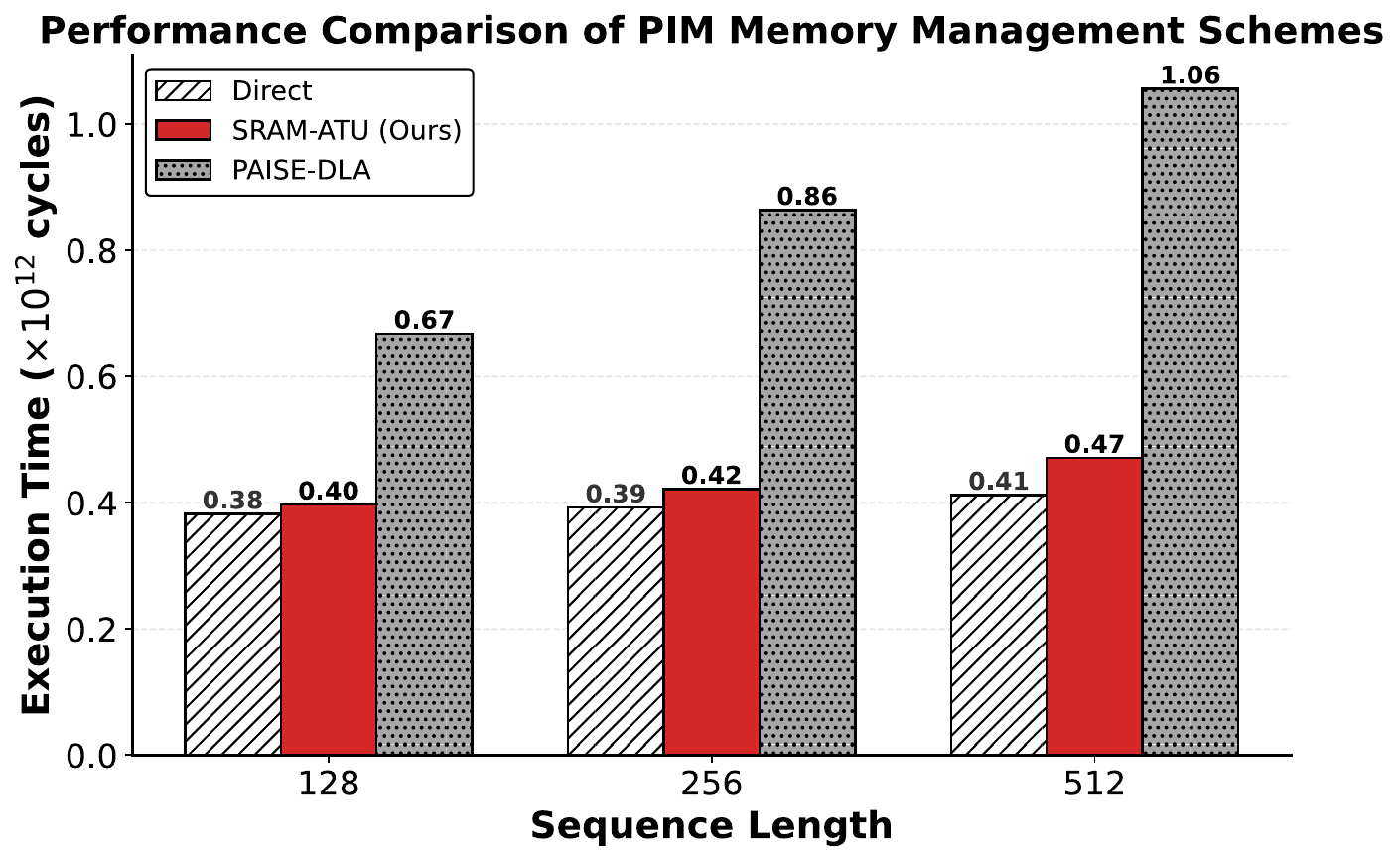}  
  \caption{Execution time of different PIM memory management schemes}
  \label{fig:ingress_time}
\end{figure}

The simulated GPU is equipped with 16,GB HBM2 memory, 1.0,TB/s memory bandwidth, and a 1.0,GHz memory clock. The PIM subsystem is modeled using Samsung Aquabolt-XL HBM-PIM. GPU memory and PIM memory are assigned independent address spaces and memory controllers, while the proposed ATU transparently maps GPU logical addresses to PIM physical locations.

%Table~\ref{tab:model_config} summarizes the evaluated Transformer models. Unless otherwise specified, sequence lengths are set to 256, 512, 1024, and 2048 tokens.

%\begin{table}[htbp!]
%\centering
%\caption{Architecture of different Models}
%\label{tab:model_config}
%\begin{tabular}{|c|c|c|c|c|c|}
%\hline
%\textbf{Model} & \textbf{Hidden} & \textbf{Heads} & %\textbf{Head Dim} & \textbf{Layers} & \textbf{FFN} \\
%\hline
%\hline
%GPT-2-small & 768 & 12 & 64 & 12 & 3072 \\
%\hline
%Llama2-7B & 4096 & 32 & 128 & 32 & 11008 \\
%\hline
%Qwen2-7B & 3584 & 28 & 128 & 28 & 18944 \\
%\hline
%Deepseek-7B & 4096 & 32 & 128 & 30 & 18944 \\
%\hline
%\end{tabular}
%\end{table}

\subsection{Performance Evaluation}

Fig.~\ref{fig:breakdown} compares GPU-only execution, PAISE, and LLM-PTP.
Overall, both GPU--PIM approaches significantly outperform the GPU-only baseline, and the performance advantage increases with sequence length as decoding becomes increasingly memory-bound. Across all evaluated settings, LLM-PTP consistently achieves the best performance.

Compared with the GPU-only baseline, LLM-PTP achieves up to 1.60$\times$ speedup. Relative to PAISE, LLM-PTP improves end-to-end decoding performance by $6.0\%--8.3\%$. These gains primarily originate from two sources: (1) eliminating GPU-side DLA overhead through SRAM-assisted address translation, and (2) improving operator-placement decisions using runtime-corrected scheduling.

Fig.~\ref{fig:speedup} further evaluates the proposed scheduling mechanism. Compared with the static offloading policy of PAISE \cite{lee2025paise}, LLM-PTP achieves up to $4.3\%$ speedup on GPT-2 \cite{comcom_gpt2_small_hf} and $4.0\% $ speedup on Llama2-7B \cite{llama2_7b_hf}. The benefit is most pronounced for short and medium decoding lengths, where runtime variability causes larger discrepancies between static estimates and actual execution behavior. As sequence length increases, operator behavior becomes increasingly stable, causing dynamic and static scheduling decisions to gradually converge.

\subsection{Translation Overhead Analysis}
% We compare three GPU-to-PIM ingress mechanisms:
% \begin{itemize}
% \item Direct Offloading;
% \item PAISE DLA-based adaptation;
% \item SRAM-ATU translation (LLM-PTP).
% \end{itemize}

\begin{figure}[htbp]
	\centering
	\includegraphics[width=0.45\textwidth]{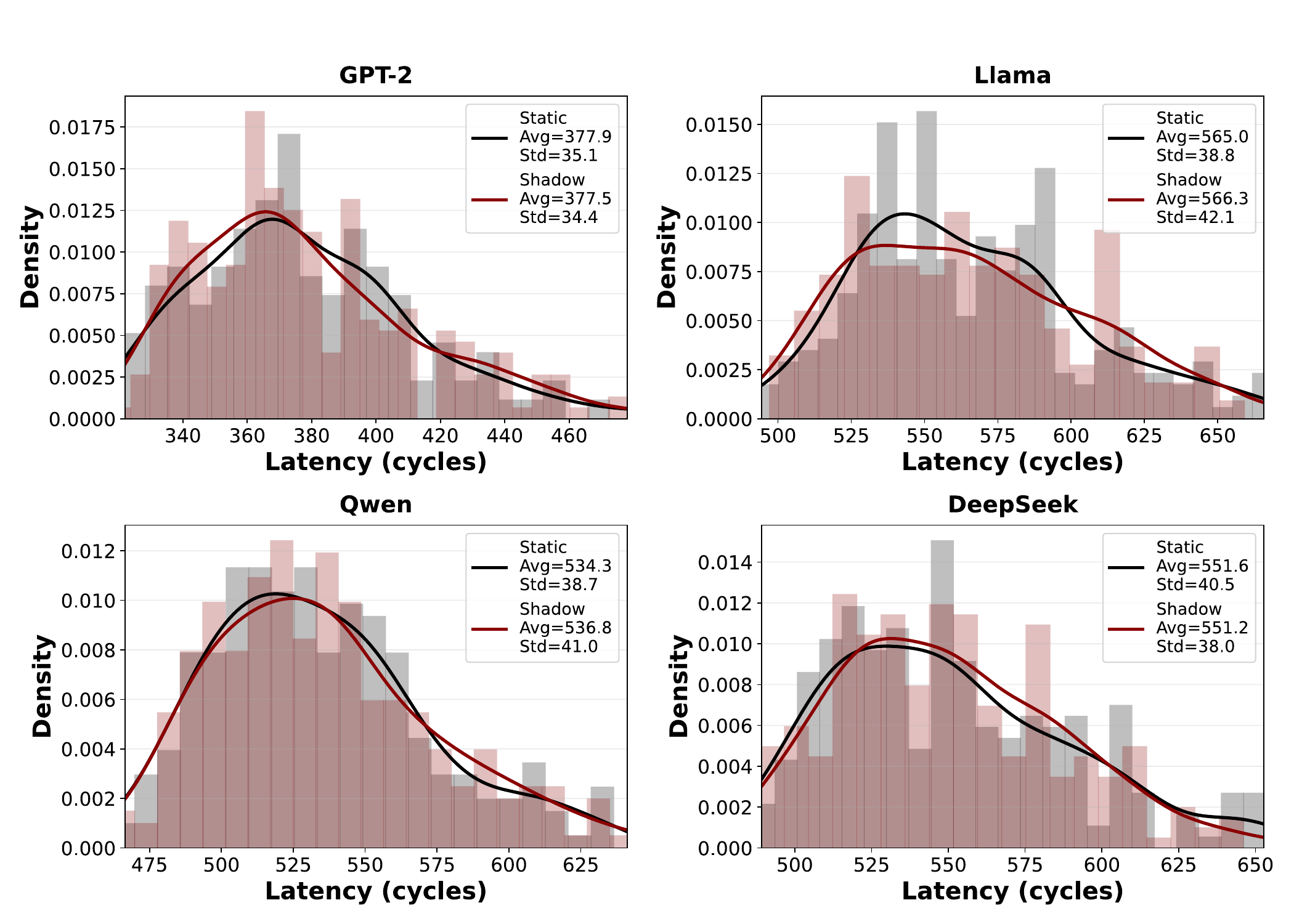}
	\caption{Per-token decoding latency across 4 representative LLM models, comparing static PAISE layout (black) and our Active/Shadow dynamic layout (red). Dashed lines represent the average latency of each scheme.}
	\label{fig:token_latency}
\end{figure}

We compare three GPU-to-PIM ingress mechanisms: Direct Offloading, PAISE DLA-based adaptation, and SRAM-ATU translation (LLM-PTP).

%\begin{table}[htbp!]
%\centering
%\caption{Normalized execution time of different PIM ingress %schemes}
%\label{tab:ingress_norm}
%\begin{tabular}{|l|l|l|l|}
%\hline
%\textbf{Sequence Length} & \textbf{Direct} & \textbf{SRAM-%ATU} & \textbf{PAISE-DLA} \\
%\hline
%\hline
%128 & x1.000 & x1.039 & x1.74 \\
%\hline
%256 & x1.000 & x1.075 & x2.21 \\
%\hline
%512 & x1.000 & x1.143 & x2.56 \\
%\hline
%\end{tabular}
%\end{table}
Fig.~\ref{fig:ingress_time} summarizes the results.
Direct Offloading provides the theoretical lower bound because it performs no layout optimization. SRAM-ATU remains close to this lower bound while preserving address-space manageability and PIM utilization. In contrast, PAISE incurs substantially higher overhead because data must first be reorganized on the GPU.

Normalized to Direct Offloading, SRAM-ATU introduces only $3.9\%--14.3\%$ additional latency, whereas PAISE incurs 1.74$\times$-2.56$\times$ overhead. These results demonstrate that hardware-assisted translation effectively replaces expensive GPU-side data-layout adaptation.

The SRAM storage requirement is also modest. Under a 16,KB management granularity, a complete mapping table requires approximately 8,MB SRAM. Even with Active/Shadow support, the total storage overhead remains below 10,MB, corresponding to less than $2\%$ of the die area of a modern accelerator-class processor.

\subsection{Runtime Remapping Effectiveness}
Fig.~\ref{fig:token_latency} evaluates the proposed Active/Shadow remapping mechanism.
The results show that runtime remapping introduces negligible average overhead. Across all evaluated models, the average latency difference between static and dynamic layouts remains below $0.5\%$, indicating that address-translation and table-management costs are effectively hidden from the critical execution path.

More importantly, dynamic remapping substantially improves latency stability. By continuously monitoring bank utilization and reorganizing data placement in the background, LLM-PTP reduces these pathological cases and lowers tail latency.

%More importantly, dynamic remapping substantially improves latency stability. Under static layouts, bank conflicts and row-buffer interference occasionally generate high-latency decoding steps. By continuously monitoring bank utilization and reorganizing data placement in the background, LLM-PTP reduces these pathological cases and lowers tail latency.

%For example, on Llama2-7B, the maximum observed decoding latency decreases from 750 cycles to 690 cycles, corresponding to an $8.0\%$ reduction in 99th-percentile latency. This improvement is particularly important for latency-sensitive online inference services.

\begin{table}[htbp!]
  \centering
  \caption{Address Adaptation Energy Breakdown (Llama2-7B, 4K-Seq)}   
  \begin{tabular}{|l|l|l|l|}
    \hline
    \textbf{Component} & \textbf{GPU} & \textbf{Ours} & \textbf{Savings} \\
    \hline
    \hline
    data read & 298.800 mJ & 0.1876 mJ & \textbf{298.6124 mJ} \\
    \hline
    Address translation & 66.400 mJ & 0.0536 mJ & 66.3464 mJ \\
    \hline
    write-back/Map update & 298.800 mJ & 0.0268 mJ & 298.7732 mJ \\
    \hline
    \textbf{Total Energy} & \textbf{664.000 mJ} & \textbf{0.2680 mJ} & \textbf{663.7320 mJ} \\
    \hline
  \end{tabular}
  \label{tab:power}
\end{table}

\subsection{Energy Efficiency}
Table~\ref{tab:power} reports the energy consumption of GPU-side DLA and SRAM-ATU address adaptation.
Because SRAM-ATU replaces full data-layout reconstruction with lightweight table lookups, it significantly reduces both data-movement and address-processing energy. For a Llama2-7B workload with a 4K context length, SRAM-ATU reduces address-adaptation energy by approximately 664,mJ compared with GPU-driven DLA.

%These results demonstrate that LLM-PTP not only improves performance but also provides a substantially more energy-efficient mechanism for GPU--PIM integration.

%%%%%%%%%%%%%%%%

\section{Related Work}
GPU--PIM architectures have shown promise for accelerating memory-bound LLM inference. PAISE \cite{lee2025paise} improves decoding performance through operator offloading and data-layout optimization, but relies on GPU-side preprocessing and static scheduling. PIMphony \cite{kwon2026pimphony}, BlockPIM \cite{li2025blockpim}, ORCHES \cite{Li2025ORCHES}, and Hwang et al. \cite{Hwang2025Hard} explore dynamic allocation and data management within PIM systems, yet often require specialized hardware support or focus on localized optimizations. In contrast, LLM-PTP provides transparent address translation, adaptive scheduling, and online remapping, enabling lightweight and deployable GPU--PIM coordination for long-context LLM inference.

\section{CONCLUSION}
This work focuses on how GPU-PIM heterogeneous systems can improve computational parallelism and spatial utilization by leveraging LLM-PTP to achieve dynamic task scheduling and transparent address management. The results show that both dynamic scheduling and middleware memory space management effectively enhance the inference speed of LLMs on GPU-PIM heterogeneous systems.

% \section*{Acknowledgment}

% The preferred spelling of the word ``acknowledgment'' in America is without 
% an ``e'' after the ``g''. Avoid the stilted expression ``one of us (R. B. 
% G.) thanks $\ldots$''. Instead, try ``R. B. G. thanks$\ldots$''. Put sponsor 
% acknowledgments in the unnumbered footnote on the first page.

\bibliographystyle{IEEEtran}
\bibliography{sample-base}

\end{document}